\documentclass[runningheads]{llncs}

\usepackage[T1]{fontenc}

\usepackage{subfigure}
\usepackage{graphicx}

\usepackage{cite}
\usepackage{color}

\usepackage{multirow}
\usepackage[skip=5pt]{caption}

\begin{document}

\title{Structured Practices in Solo Full-Stack Development: An Exploratory Case Study}

\titlerunning{Structured Practices in Solo Full-Stack Development}

\author{
James Ashby\inst{1} \and
Maria Salama\inst{1,2}\orcidID{0000-0002-3184-683X} 
}

\authorrunning{J. Ashby \& M. Salama}

\institute{
Sheffield Hallam University, Sheffield, UK 
\email{b8005514@exchange.shu.ac.uk}\\
\and
Northumbria University, Newcastle, UK \\
\email{maria.salama@northumbria.ac.uk}
}

\maketitle              

\begin{abstract}
Agile methodologies dominate team-based software development but have received limited attention in solo development contexts, particularly in full-stack projects where a single developer manages both backend and frontend. This exploratory case study investigates the application of adapted agile practices in solo full-stack software development through a seven-week empirical study. A \textit{Pokémon Trading Card Game} companion application was developed using adapted practices including sprint planning, retrospectives, burndown tracking and automated quality assurance across seven one-week sprint iterations. Development metrics (burndown charts, GitLab analytics, code coverage reports) and qualitative retrospective data were collected and analysed to evaluate practice effectiveness. Results indicate that time-boxed iterations and incremental development translate effectively to solo contexts, with sprint capacity increasing 14.5\% whilst completion accuracy improved from 93.3\% to 96.3\%. Code quality metrics showed consistent improvement as agile practices became routinised, achieving 95.26\% backend test coverage. However, collaborative practices such as sprint reviews and daily standups required significant modification for solo application. This study provides empirical insights into agile practices adaptation for solo developers and establishes a foundation for future research on individual software development methodologies.

\end{abstract}

\section{Introduction}
\label{sec_introduction}
Solo software development, where a single developer undertakes an entire project, represents a significant segment of the software industry. Survey data indicates that approximately 60\% of Brazilian software companies began with only one developer, with mobile and web applications proving particularly popular among freelance developers due to their small size and increased business deployment. Despite this prevalence, most solo developers do not employ formal software processes, while research in software development methodologies has focused on small, medium and large teams at the expense of solo developers.

The quality of a software product is heavily dependent on the quality of the software development methodology used to build it. Agile methodologies help both start-ups and established businesses achieve quality products \cite{Lakha2023}, yet these practices were designed primarily for team-based contexts. Research shows that freelance developers rarely use systematic approaches, and when solo developers adapt existing team methods, this may compromise both methodology and product quality.

Whilst ISO/IEC 29110 \cite{ISOVRE2011} has become widely adopted by Very Small Entities \cite{Larrucea2016}, systematic examination of agile practice adaptation in full-stack development contexts, where a single developer must manage both backend and frontend, has received limited attention to the best of our knowledge. As such, there is a pressing need for investigating how traditional agile practices can be systematically adapted, applied, and measured in single-developer full-stack projects.

This paper presents an exploratory case study investigating the application of agile practices in solo full-stack software development. Over seven one-week sprint iterations, a \textit{Pokémon Trading Card Game} (TCG) companion full-stack application was developed using adapted agile practices including sprint planning, retrospectives, burndown tracking and automated quality assurance. The study examines which agile practices transfer effectively to solo contexts with minimal adaptation, which require modification, and which can be substituted through automation. Through analysis of quantitative metrics (sprint completion rates, test coverage, pipeline success rates) and qualitative retrospective data, this research provides empirical evidence addressing this gap.

The remainder of this paper is organised as follows: Section~\ref{sec_background} provides background on solo software development characteristics; Section~\ref{sec_agilePractices} describes agile practices and support tools identified as suitable for solo development; Section~\ref{sec_methodology} presents the research methodology; Section~\ref{sec_results} reports findings from the case study; Section~\ref{sec_discussion} interprets key findings and examines threats to validity; Section~\ref{sec_relatedWork} reviews related work; and Section~\ref{sec_conclusion} concludes the paper.

\section{Background}
\label{sec_background}
This section outlines the characteristics of solo software development.

A substantial proportion of software-producing organisations operate as Very Small Entities (VSEs), typically comprising up to 25 people \cite{Larrucea2016}, with solo software development\textemdash where a single developer undertakes an entire project \textemdash representing a significant segment. Survey data indicates that approximately 60\% of Brazilian software companies began with only one developer \cite{Pagotto2016}, yet most solo developers do not employ formal software processes.

Solo development remains widely adopted due to cost efficiency and suitability for rapid prototyping and early-stage experimentation, particularly for exploratory or market-oriented innovation where reduced overheads and fast iteration cycles support swift idea validation. Software start-ups and solo development contexts face high volatility in technologies and markets, with severe resource constraints, time pressure and uncertainty as defining characteristics \cite{Giardino2014}. In such contexts, flexibility plays a more important role than rigid structure \cite{Sutton2000}.

The need to accommodate frequent changes makes agile methodologies particularly viable for solo development, as agile approaches embrace change through iterative development and fast releases that shorten lead time from conception to deployment \cite{Giardino2014}. However, customer involvement—a core agile principle—presents challenges for solo developers working on research prototypes, academic projects, or early-stage product ideas without consistent user feedback, where requirements tend to be explored and validated through frequent product releases rather than direct customer interaction \cite{Klotins2019}.

\section{Agile Practices and Tools for Solo Full-Stack Software Development}
\label{sec_agilePractices}
This section describes agile practices and support tools identified 
through literature review as suitable for solo full-stack software 
development. The application of these practices and tools in the case 
study is detailed in Section~\ref{sec_methodology}.

\subsection{Agile Practices}
\label{sec_agilePractices_practices}
Scrum and Extreme Programming (XP) are the most popular agile methods, each incorporating different agile practices that address specific development aspects \cite{Diebold2014}. For solo development, we identified the following practices that could be meaningfully adapted for solo contexts.

\textit{Sprint Iterations} divide workloads into 1--3 week periods, with each sprint aiming to deliver a potentially shippable product or feature that can be reviewed at conclusion \cite{Srivastava2017}. Incomplete issues can be carried to subsequent iterations.

\textit{Issue and Sprint Backlog}, used in both Scrum and Kanban, track work tasks including user stories, bug fixes, documentation and research \cite{Srivastava2017}. A well-maintained backlog enables smooth sprint transitions and provides macro-level visibility of development, while helping outline overall plans and reduce scope creep.

\textit{Sprint Planning} occurs at the beginning of each iteration, involving backlog review, sprint objective definition, issue selection, and task prioritisation. Planning Poker \cite{Cohn2005} estimates issue complexity using the Fibonacci sequence up to 5, with higher estimates indicating issues requiring decomposition.

\textit{Sprint Retrospectives} enable reflection over sprint iterations, examining \textit{what went well}, \textit{what went wrong} and \textit{what should change} in subsequent sprints. This structured introspection enables learning, provides motivation through achievement recognition and facilitates continuous improvement.

\textit{Kanban Board} allows visualising and coordinating work tasks through multiple columns, typically ``backlog, in progress, done'', providing immediate visibility of development status \cite{Souza2019}.

\subsection{Support Tools}
\label{sec_agilePractices_tools}
The following support tools were identified  to enable implementation of the selected agile practices.

\textit{GitLab} \cite{GitLab} is a DevOps platform supporting version control, configuration management and agile development features. Version control stores backups and enables version switching, supporting trunk-based development where developers merge small, frequent updates to a core branch, enabling continuous integration with automated testing and code coverage monitoring. GitLab supports identified practices through: iterations and milestones for sprint tracking with progress indicators; issue backlog creation with customisable Kanban boards and custom tags for categorising work types (research, user stories, bug fixes, documentation); and issue weighting for complexity estimation using Planning Poker, with automatic weight summation per sprint.

For retrospective documentation, a simpler visual tool was selected.

\textit{Trello} \cite{Trello} is a collaborative tool supporting Kanban board creation, brainstorming and task management. The ease of board creation with customisable cards makes it suitable for sprint retrospectives, enabling developers to record thoughts in \textit{sticky note} style.

\section{Research Methodology}
\label{sec_methodology}
This section presents the product developed (Section~\ref{sec_methodology_product}) and the employment of agile practices and tools (Sections~\ref{sec_methodology_practices} and~\ref{sec_methodology_tools} respectively).

\subsection{Development Product}
\label{sec_methodology_product}
The development product is a companion application for the \textit{Pokémon Trading Card Game} (TCG), a two-player collectible trading card game where players compete using 60-card decks \cite{PokemonOfficialWebsite}. The \textit{Pokémon Company} identifies three primary user types: \textit{Card Fans} (collectors), \textit{Friendly Battlers} (casual players) and \textit{Competitive Battlers} (tournament players). The companion application addresses all three user types through four core features: card collection management (digital collection tracking, set completion visualization, total collection value), card search and discovery (filtering by name, number, expansion set), deck building and management (deck creation, owned versus wanted card indicators, deck valuation), and market valuation (current pricing integration for cards, collections and decks).

This product provided sufficient complexity for a seven-week development  cycle whilst offering diverse features organisable into distinct user  stories across multiple sprint iterations. Additionally, the range of functional and non-functional requirements—including authentication, API integration, CRUD operations, security, accessibility, and testing—provided  realistic full-stack development challenges suitable for evaluating agile practices in solo contexts.

\begin{figure}[!htb]
\centering
\vspace{-10pt}
\includegraphics[width=0.95\textwidth]{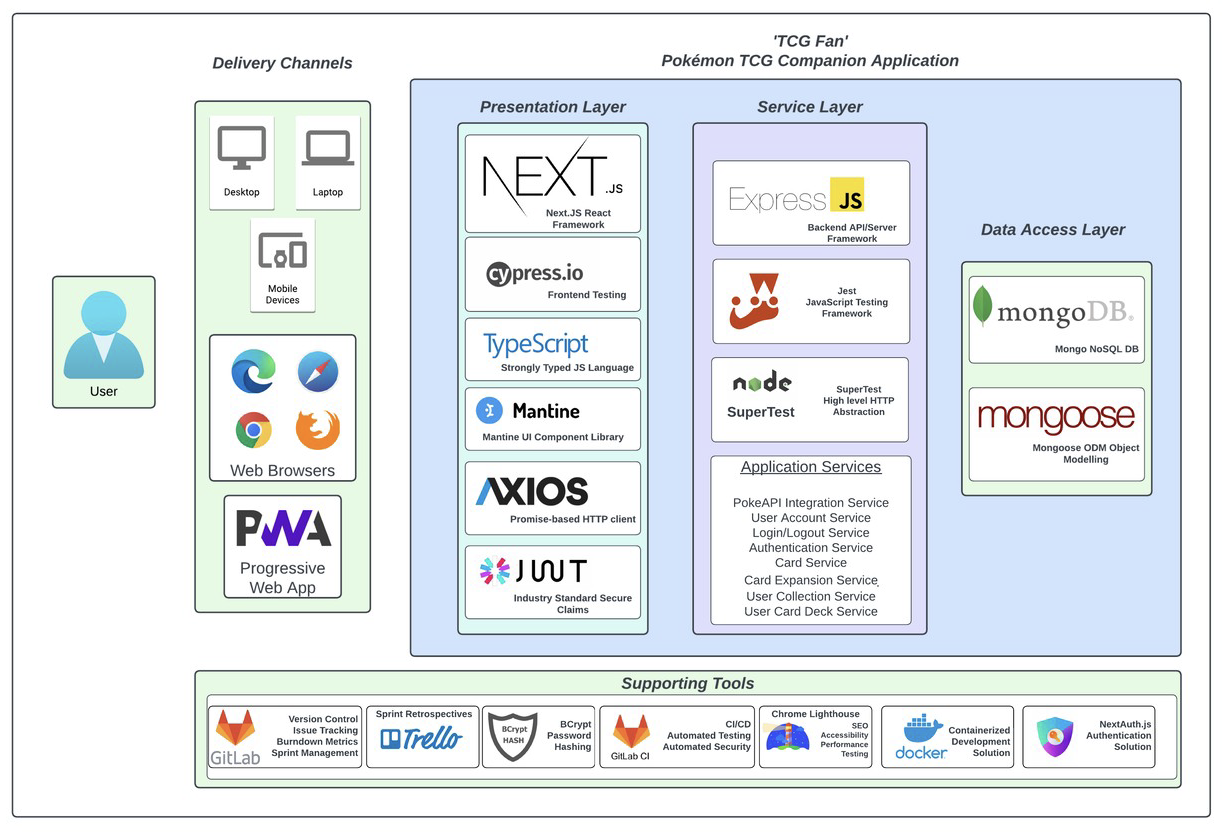}
\caption{Three-tier product architecture}
\label{fig_architecture}
\vspace{-10pt}
\end{figure}

The application followed the IBM three-tier architecture pattern with Next.js/\allowbreak TypeScript (presentation tier), Express.js with services for authentication and data management integrated with the \textit{Pokémon TCG} API (service tier), and MongoDB with Mongoose ODM (data access tier), as shown in Figure~\ref{fig_architecture}.

\vspace{-10pt}

\subsection{Employment of Agile Practices}
\label{sec_methodology_practices}
The agile practices were employed throughout the seven-week development period to structure and manage the solo development process as follows.

\textit{Sprint Zero} was conducted as an extended preparatory sprint focusing on establishing foundational elements. Activities included: (i) creating SMARTT requirements derived from user personas developed using Design Thinking principles \cite{Foster2019}; (ii) establishing the initial issue backlog for the first two sprints; (iii) setting up the GitLab repository structure; and (iv) configuring the project infrastructure. This preparatory phase ensured clear requirements and a well-defined starting point for development sprints.

\textit{Sprint Structure} comprised seven one-week iterations. Each sprint aimed to deliver a potentially shippable increment, with incomplete issues carried forward to subsequent iterations. Burndown charts tracked both issue count and issue weight (story points) for each sprint, displaying \textit{total issues/weight} on the vertical axis and sprint duration on the horizontal axis, providing real-time visibility into progress \cite{GitLab} \cite{Berczuk2007}.

\textit{Issue Backlog Management} utilised standardised templates including descriptions and ``Given, When, Then'' acceptance criteria \cite{Stolberg2009}. Issues were categorised using labels (user stories, bug fixes, documentation, research) and maintained throughout development, providing macro-level visibility of the overall plan whilst enabling smooth sprint transitions.

\textit{Sprint Planning} were conducted at the beginning of each iteration, and Planning Poker was used to estimate issue complexity. Estimation accuracy improved through iterative application. Sprint capacity demonstrated adaptive characteristics through two mechanisms: additional issues were drawn from the backlog when sprints progressed ahead of schedule, whilst re-estimation occurred when issues proved more complex than anticipated. Capacity evolved from conservative initial allocations (20 points, Sprints 1--2) to higher levels in later sprints (30 points, Sprint 6), indicating improved estimation confidence and development velocity.

\textit{Sprint Retrospectives} were conducted at each sprint's conclusion using a three-column format: \textit{What Went Well}, \textit{What Didn't Go So Well} and \textit{Actionable Items}. This enabled systematic reflection on achievements, challenges and concrete improvements, creating a feedback loop driving continuous process improvement. Retrospectives were documented using Trello's Kanban board.

\textit{Kanban Board Workflow} visualised sprint backlog issues through three columns (backlog, in progress, done), providing clear progress representation and helping identify development bottlenecks. Boards were customised to display issues specific to each sprint iteration.

\textit{Version Control} employed trunk-based development with a \texttt{dev} branch for core integration and individual feature branches for each issue. The \texttt{main} branch was reserved for final release. This enabled continuous integration with automated testing and code coverage monitoring on every push, whilst providing checkpoint management and isolated feature experimentation.

\subsection{Employment of Support Tools}
\label{sec_methodology_tools}

\textit{GitLab} served as the primary development platform, supporting version control and agile practices implementation. Iterations and milestones were created for each sprint with one-week durations, enabling progress tracking. Issue tracking utilised standardised templates with acceptance criteria, displayed on customisable Kanban boards with labels distinguishing issue types. Issue weighting implemented Planning Poker, with milestone totals enabling workload planning and mid-sprint re-estimation when necessary.

A CI/CD pipeline automated testing and quality assurance, executing on every code push to run backend unit tests, calculate code coverage and scan for security vulnerabilities. Merge requests displayed coverage changes and vulnerability notifications. GitLab analytics tracked pipeline success rates and durations, issues created, and merge requests merged, enabling evaluation of CI/CD effectiveness. Code coverage reports generated through automated testing achieved over 95\% backend coverage with 79 unit tests, whilst frontend end-to-end testing reached 13 tests due to time constraints. Coverage percentages served as quality indicators and motivated comprehensive testing.

\textit{Trello} documented sprint retrospectives across all seven iterations using Kanban boards with cards organised into three columns (What Went Well, What Didn't Go So Well, Actionable Items). This visual format enabled structured reflection and created a comprehensive record of process evolution and improvements implemented throughout development.

\section{Results}
\label{sec_results}
This section presents the findings from the case study examining the application of agile practices in solo full-stack development. Quantitative data from GitLab analytics are presented alongside qualitative observations from sprint retrospectives to provide a comprehensive view of agile effectiveness in solo context.

\subsection{Overview of Seven-Week Development Study}
The case study was conducted over seven one-week sprint iterations (from 15 February to 15 April 2023). During this period, a full-stack \textit{Pokémon TCG} companion application was developed using a three-tier architecture comprising Next.js for the frontend, Express.js for the backend and MongoDB for data persistence. The development period resulted in the completion of the 17 functional requirements (100\%) defined during Sprint Zero planning phase. A total of 67 issues were resolved out of 76 issues created (88.2\% completion rate), with 42 merge requests integrated into the main codebase.

\subsection{Sprint Execution and Velocity}
\textbf{Sprint Planning and Workload Management.} 
Analysis of burndown and burnup charts across the seven sprint iterations revealed distinct patterns in workload management and completion rates, as presented in Table~\ref{tbl_sprintsSummary}. Issue completion percentages exceeded 100\% in five sprints, indicating mid-sprint scope additions, all of which were completed within the sprint boundary. Weight completion remained consistently high, with five sprints achieving 100\%, and Sprints 1 and 5 achieving 80\% and 89\% respectively. All planned issues were completed within their designated sprints for Sprints 1--6, demonstrating effective time-boxing where sprint boundaries provided meaningful planning horizons and sprint planning accurately matched capacity.

\begin{table}[h]
\centering
\vspace{-12pt}
\caption{Sprint-by-Sprint Completion Summary}
\label{tbl_sprintsSummary}
\begin{scriptsize}
\begin{tabular}{|c|ccc|ccc|}
\hline
\multirow{2}{*}{Sprint} & 
\multicolumn{3}{c|}{Issues} & 
\multicolumn{3}{c|}{Weight} \\
\cline{2-7}
 & Planned & Completed & \% 
 & Planned & Completed & \% 
 \\
\hline
1 & 10 & 10 & 100 & 20 & 16 & 80 \\
2 & 8 & 9 & 112.5 & 20 & 20 & 100 \\
3 & 7 & 12 & 171 & 28 & 28 & 100 \\
4 & 8 & 9 & 112.5 & 22 & 22 & 100 \\
5 & 6 & 10 & 167 & 27 & 24 & 89 \\
6 & 6 & 11 & 183 & 30 & 30 & 100 \\
7 & 4 & 10 & 250 & 21 & 21 & 100 \\
\hline
\end{tabular}
\end{scriptsize}
\vspace{-10pt}
\end{table}

\begin{figure}[!htb]
\vspace{-10pt}
    \centering
    \subfigure[Sprint 1]{%
        \includegraphics[width=0.48\textwidth]{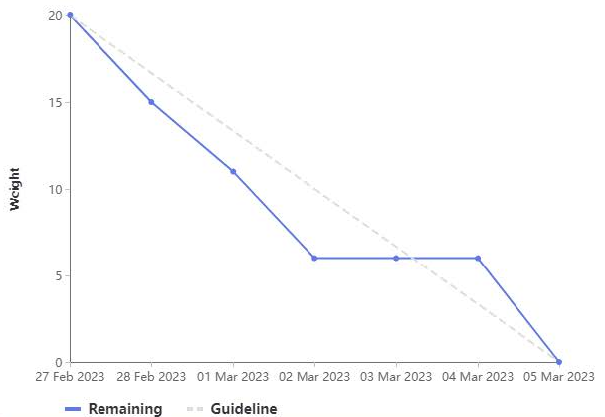}
        \label{ffig_burndown_issueW_s1}
    }
    \hfill
    \subfigure[Sprint 6]{%
        \includegraphics[width=0.48\textwidth]{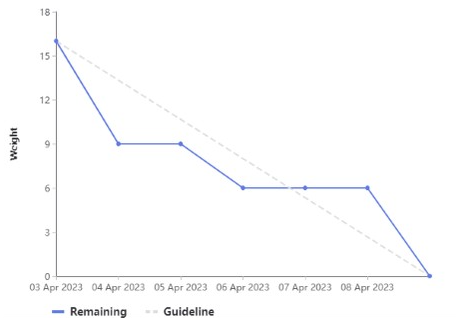}
        \label{fig_burndown_issueW_s6}
    }
    \caption{Representative Burndown Charts (issue weight) Comparison: (a) Sprint 1 and (b) Sprint 6}
    \label{fig_burndown_issueW}
    \vspace{-10pt}
\end{figure}

Figure~\ref{fig_burndown_issueW} demonstrates evolution in execution consistency, with Sprint 1 exhibiting irregular progress with prolonged plateaus whilst Sprint 6 demonstrated smooth, consistent completion despite 50\% higher workload. This evolution from irregular to smooth execution patterns was consistent across all seven iterations with progressive improvement in trajectory alignment. Sprint capacity increased from 22.7 weight average (Sprints 1--3) to 26.0 weight (Sprints 5--7), an increase of 14.5\%, whilst completion accuracy improved from 93.3\% to 96.3\%.

\textbf{Estimation Accuracy and Learning Effects.} 
Progressive improvement in estimation accuracy was evident across the seven-week period, with Sprint Zero backlog planning (30 issues created) facilitating higher initial productivity through systematic backlog reduction. Sprint 6 retrospective noted ``\textit{much better estimation this week, was able to complete issues more effectively and efficiently}", providing qualitative validation of quantitative trends. Weight completion accuracy improved from 93.3\% (early sprints) to 96.3\% (late sprints), coinciding with increased workload capability. This demonstrates that improved estimation occurred alongside rather than instead of capacity growth.

\textbf{Development Velocity.} 
Development velocity, measured through issue completion and merge request frequency, demonstrated progressive improvement. Sprint capacity and completion accuracy both improved substantially, with early sprints showing establishment-phase characteristics and later sprints demonstrated matured execution. Merge request frequency increased from 5.3 per week (Sprints 1--3) to 7.0 per week (Sprints 5--7), a 32\% increase suggesting genuine learning effects rather than deadline-driven acceleration. The relationship between planned capacity and actual completion evolved from conservative planning to optimal utilisation, indicating planning accuracy improvement and genuine velocity gains. Velocity consistency showed moderate initial variability with subsequent stabilisation at high performance.

\subsection{Development and Quality Assurance}
\begin{figure}[!htb]
\centering
\vspace{-10pt}
\includegraphics[width=0.7\textwidth]{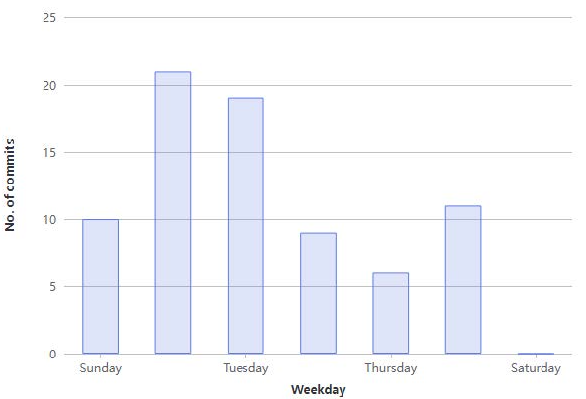}
\caption{Commit breakdown average per weekday across seven sprints}
\label{fig_commitAvg}
\vspace{-10pt}
\end{figure}

\textbf{Daily Development.} 
Commit activity analysis revealed consistent daily patterns with development occurring on six of seven days across all sprint iterations. Figure~\ref{fig_commitAvg} presents the weekday distribution showing Monday-Tuesday peak activity and Saturday minimal engagement. This distribution remained stable across all sprints, indicating sustained adherence to daily practices rather than deadline-driven concentration. Consistent weekly patterns suggested established work rhythm, whilst minimal Saturday activity indicated maintained work-life boundaries.

\vspace{-10pt}

\textbf{Continuous Integration and Pipelines.} 
Merge request activity demonstrated steady progression from 4 (Sprint 1) to 8 (Sprints 5--6), with integration frequency increasing 32\% from 5.3 to 7.0 per week, suggesting genuine learning effects. Continuous integration pipeline statistics showed 187 of 232 executions succeeding (80.95\%) and 44 failed (19.05\%), preventing problematic code integration and demonstrating the value of automated quality gates in solo contexts that lack peer review. The pipeline, implemented in Sprint 2, maintained consistent 4--5 minute duration throughout all sprints, indicating sustained testing coverage without time-pressure degradation.

\begin{figure}[!htb]
\centering
\vspace{-5pt}
\includegraphics[width=0.95\textwidth]{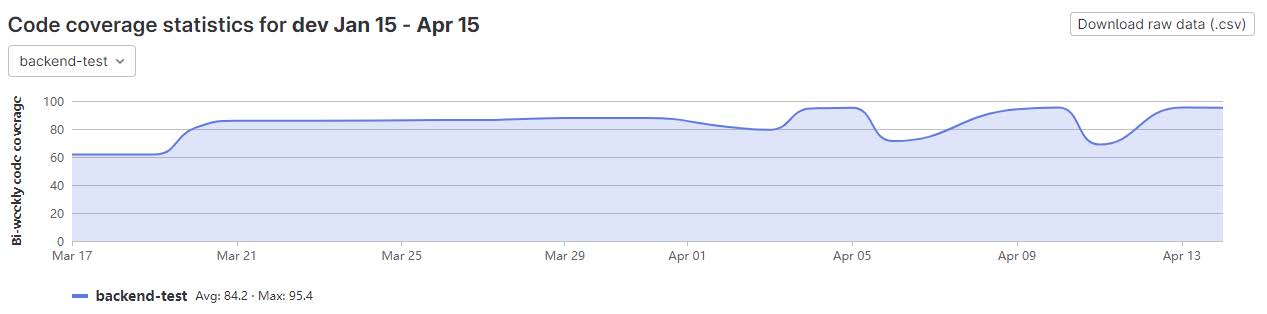}
\caption{Backend test coverage progression}
\label{graph_test}
\vspace{-10pt}
\end{figure}

\textbf{Test Coverage and Quality.} 
Backend test coverage demonstrated consistent growth, reaching 95.26\% upon completion and exceeding the 85\% professional threshold. Figure~\ref{graph_test} illustrates coverage progressing from 60\% (Sprint 2) to 85\% (Sprint 3) with rapid growth during dedicated test efforts, stabilising at 85--90\% (Sprints 4--5), then achieving 95.4\% peak (Sprint 6), with volatility reflecting database refactor followed by test development. Final coverage included 95.26\% statements, 97.82\% functions and 95.07\% lines, with 79 passing tests covering API endpoints, business logic, data models and authentication. However, frontend testing remained minimal (one page end-to-end), a limitation acknowledged in retrospectives attributed to time constraints and deliberate backend prioritisation.

\vspace{-10pt}

\subsection{Application and Adaptation}
\textbf{Agile Practices Implementation.} 
Throughout the study period, core agile practices (time-boxed sprints, retrospectives, planning, burndown tracking) were maintained with minimal adaptation. Collaborative practices (sprint reviews, daily standups, code review) were adapted or substituted: sprint reviews became implicit self-assessment; daily standups were replaced by consistent commits (6 of 7 days); and code review was substituted with automated pipelines. All seven planning and retrospective sessions were completed (7.7\% of total effort), with sustained 100\% ceremony completion demonstrating disciplined practice despite lacking team accountability.

\textbf{Retrospective Insights and Adaptations.} 
Analysis of seven retrospectives revealed recurring positive themes (infrastructure achievements, feature delivery, code quality) and challenges (frontend testing difficulties in 6 of 7 sprints, estimation inaccuracies resolved by Sprint 6, technology learning curves). Retrospectives documented psychological benefits, with structured practices providing ``\textit{clarity and morale moving into the next sprint}'', including reduced uncertainty, clearer prioritisation and progress visibility. Five major adaptations were documented: UI framework migration (Sprint 3), research spikes (Sprint 4), backend architectural refactor (Sprint 6), scope adjustments (Sprint 6) and testing prioritisation (Sprints 6--7), demonstrating responsive methodology evolution. Sprint 6 retrospective noted ``\textit{much better estimation this week}, aligning with quantitative peak performance, whilst Sprint 5 acknowledged bugs causing estimation inaccuracies, contextualising sub-90\% completion. This convergence demonstrated that retrospective observations accurately reflected measurable patterns.

\subsection{Summary of Results}
The seven-week case study demonstrated that appropriately adapted agile practices enabled measurable improvements in execution effectiveness, sustained quality assurance and psychological benefits. Key findings included: (i) progressive sprint execution improvement with capacity increasing 14.5\% whilst completion accuracy improved from 93.3\% to 96.3\%, burndown patterns evolving from irregular to smooth trajectories; (ii) sustained daily practices with consistent engagement (6 of 7 days) and 32\% integration frequency increase; (iii) high quality assurance through automated testing (95.26\% backend coverage) and pipelines (80.95\% success rate) preventing problematic integrations, though frontend testing remained limited; (iv) consistent velocity despite increasing complexity indicating genuine capability improvement; (v) five documented methodology adaptations demonstrating responsive evolution with qualitative-quantitative convergence validating observations; and (vi) sustainable core practice implementation (100\% ceremony adherence, 7.7\% overhead) with automated quality gates substituting peer review and structured reflection providing motivational benefits. These findings provided empirical evidence that agile practices, when adapted for individual development, enable improvements in capacity, quality and execution consistency alongside psychological benefits.

\section{Discussion}
\label{sec_discussion}
\subsection{Interpretation of Key Findings}
\textbf{Progressive Learning Effects in Solo Agile.}
Quantitative data revealed clear learning effects: sprint capacity increased (14.5\%) whilst completion accuracy improved, with consistent commit patterns and stable daily velocity (1.39--1.40 issues/day) indicating increased capacity resulted from improved efficiency rather than intensified effort. Burndown chart evolution from irregular trajectories in early sprints to smooth progressions in later sprints provided visual corroboration. Notes from retrospectives (e.g., Sprint 6) are aligned with quantitative peak performance, validating that subjective assessment reflected measurable improvement. These findings align with learning curve theory, with seven sprints appearing sufficient for measurable effects to emerge.

\textbf{Effectiveness of Agile Practices in Solo Context.}
Core agile practices proved effectively applicable with appropriate adaptations (100\% ceremony completion) indicated sustainability despite lacking team accountability. Practices requiring minimal adaptation showed high value with sustainable overhead (7.7\%), whilst significantly adapted practices (sprint reviews, daily standups) remained beneficial but lost some advantages, and omitted practices (pair programming, code review) were successfully substituted through automation (80.95\% pipeline success). Frequent mid-sprint scope additions (issue completion exceeding 100\% in five sprints) represented adaptive capacity management, suggesting solo agile may benefit from relaxed scope rigidity.

\textbf{Quality Assurance Through Automation.}
Backend coverage (95.26\%) and pipeline success (80.95\% ) demonstrated that automated quality gates can substitute peer review, with 44 failed pipelines preventing problematic code integration. However, backend versus frontend testing disparity highlighted capacity limits, with deliberate backend prioritisation reflecting time constraints and suggesting solo developers may require scope reduction or timeline extension for comprehensive full-stack testing.

\textbf{Psychological Benefits of Structured Practices.}
Retrospectives revealed psychological benefits, with structured reflection providing clarity and morale, whilst consistent completion despite no external accountability suggested intrinsic value. Documented benefits (reduced uncertainty, clearer priorities, progress visibility) align with self-determination theory, as sprint boundaries provided autonomy, burndown tracking enhanced competence perception, and retrospectives created self-relatedness. This may explain why practices, despite 7.7\% overhead, were sustained, as motivational benefits may justify overhead through improved satisfaction and reduced burnout risk.

\subsection{Effectiveness of Agile Practices in Solo Development}
This exploratory case study contributes to limited solo development literature by systematically documenting agile application by individual developers. Findings indicate agile practices can be highly effective when appropriately adapted, with effectiveness depending on project characteristics, developer discipline and practice modification willingness. Supporting evidence includes capacity improvement (14.5\%), high completion rates (100\% for six sprints), sustained quality (95.26\% coverage, 80.95\% pipeline success), five adaptations and psychological benefits. Qualifying evidence includes selective applicability, capacity limitations, overhead costs (7.7\%), discipline requirements and learning curves.

The primary contribution demonstrates measurable benefits alongside documentation of which practices transfer, require modification, or should be omitted. Convergence of quantitative and qualitative data strengthens confidence through triangulation. Agile practices appear most effective when projects span across multiple weeks, developers possess discipline, automated tooling substitutes for peer review and scope remains bounded.

\subsection{Practical Implications}
\textbf{For solo developers}, evidence-based recommendations include: (i) prioritising core practices (time-boxed sprints, retrospectives, burndown tracking) with sustainable overhead (7.7\%); (ii) adapting team practices through automation, as pipeline success (80.95\%) demonstrated that automated quality gates can substitute peer review; (iii) embracing adaptive scope management when completion remains high; (iv) investing in automation early (Sprint 2 pipeline prevented 44 problematic merges); (v) expecting a 4--6 sprint learning curve, with effectiveness improving substantially from Sprint 1 (80\% completion) to Sprint 6 (100\% completion); and (vi) managing scope realistically, as capacity constraints necessitate conservative scoping or extended timelines for comprehensive full-stack testing.

\textbf{For researchers}, this exploratory study identifies research directions: (i) comparative studies across multiple solo developers would address generalisability limitations of the $n=1$ design, revealing whether observed effects reflect general patterns or participant-specific characteristics; (ii) longitudinal investigations extending beyond seven weeks would determine whether improvements plateau or continue, and whether practices remain sustainable for long-term; and (iii) investigation of optimal practice subsets would identify which specific agile practices provide highest value-to-overhead ratios, enabling evidence-based recommendations for practice selection in solo development contexts.

\subsection{Threats to Validity}
The threats to validity of this study are examined across the following four dimensions.

\textbf{Construct Validity} concerns whether metrics accurately captured agile effectiveness. Issue completion rates and commits imperfectly captured delivered value, as issues contributed identically regardless of priority. Improved estimation (93.3\% to 96.3\%) and capacity (22.7 to 26.0 weight) might reflect codebase familiarity rather than skill acquisition. Ceremony completion (100\%) and commit consistency (6 of 7 days) cannot guarantee quality execution, whilst coverage (95.26\%) does not ensure test effectiveness. Mitigation included triangulating quantitative metrics with qualitative retrospectives.

\textbf{Internal Validity} concerns whether improvements can be attributed to agile practices versus confounding factors. Progressive improvement might result from general skill development rather than methodology specifically, whilst measurement awareness might have influenced behaviour (Hawthorne effects). Mitigation included consistent protocols and convergent evidence.

\textbf{External Validity} concerns generalisation beyond this case. Single-participant design severely constrains population generalisation. The greenfield web application, modern technology stack, seven-week timeframe and academic context may not generalise to maintenance projects, resource-constrained platforms, long-term sustainability or commercial development. Mitigation included detailed context documentation.

\textbf{Conclusion Validity} concerns reliability of relationships between practices and outcomes. Single-case design provides insufficient statistics, with improvement claims relying on trend observation rather than statistical validation. Test coverage showed high reliability (automated measurement), whilst retrospective coding showed lower reliability. Consistent high performance (100\% completion) created restricted range limiting analysis. Mitigation included convergent validation and pattern replication.

Whist the identified threats constrain causal claims about agile practice effectiveness, the study's value lies in: (i) providing existence proof that solo agile implementation is viable; (ii) identifying practice adaptation patterns offering hypotheses for future testing; and (iii) contributing empirical data to limited solo development literature, establishing foundation for future multi-participant, controlled and longitudinal studies.

\section{Related Work}
\label{sec_relatedWork}
The application of agile methodologies across varying organisational scales—from start-ups to individual developers—has received considerable research attention. This section reviews empirical studies on agile practices within small entities and solo development contexts.

Research demonstrates that start-ups can effectively implement agile methodologies whilst maintaining quality and operational efficiency. \cite{Laporte2018} showed in two case studies of start-ups how VSEs adapted formal software engineering standards to agile practices, achieving low rework rates and reduced costs. Case studies by \cite{Middleton2001} confirmed that lean software development can yield rapid improvements in product quality and developer productivity, whilst \cite{Ambler2002} identified optimal balances between modelling and documentation practices. Interviews with 14 start-up leaders by \cite{Souza2019} found that version control systems and continuous integration facilitate development activities in resource-constrained environments.

In contrast, limited research has explored solo development settings where collaborative practices require adaptation. \cite{Dorman2012} validated the Solo Iterative Process through open-source development, whilst \cite{Ramingwong2017} examined Solo Scrum in a bureaucratic organisation. Existing solo development studies examined bounded contexts—open-source contributions \cite{Dorman2012}, specific organisational types \cite{Ramingwong2017}, or particular quality attributes \cite{Kusuma2022}—leaving systematic investigation of solo agile practices adaptation comparatively underexamined.

\section{Conclusion and Future Work}
\label{sec_conclusion}
This paper presents an investigation of agile practices in solo full-stack software development through a seven-week empirical study, addressing a gap in literature that predominantly focuses on team-based implementations. The study identified which practices transfer effectively to solo contexts (planning, retrospectives, time-boxing), which require modification (sprint reviews, standups), and which can be substituted through automation (code review). Additionally, the study demonstrated psychological benefits including reduced uncertainty, clearer prioritisation and enhanced progress visibility.

This exploratory case study provides foundational empirical evidence 
demonstrating solo agile viability through systematic documentation of 
practice adaptations, measurable improvements across seven sprints, and convergent quantitative-qualitative validation. Future research should address these threats through controlled experimental designs, multi-participant studies, longitudinal investigations and diverse project contexts. Evidence accumulation across such studies will progressively strengthen conclusions about agile effectiveness for solo developers.

\begin{credits}

\end{credits}

\bibliographystyle{splncs04}
\bibliography{agileDev-bib.bib}

\end{document}